\documentclass[sigconf,nonacm]{acmart}
\setcopyright{none}
\usepackage{enumitem}
\usepackage{multirow}
\usepackage{amsmath}
\usepackage{array}
\usepackage{graphicx}
\usepackage{booktabs}
\usepackage{float}
\usepackage{algorithm}
\usepackage{algpseudocode}

\newcommand{\BITaffiliation}{\affiliation{
  \department{School of Cyberspace Science and Technology}
  \institution{Beijing Institute of Technology}
  \city{Beijing}\postcode{100081}\country{China}}}
\newcommand{\Lancasteraffiliation}{\affiliation{
  \department{Department of Computing and Communications}
  \institution{Lancaster University}
  \city{Lancaster}\postcode{LA1 4YW}\country{U.K.}}}

\makeatletter
\@ifundefined{hyxmp@parse@acmart}{}{\let\hyxmp@parse@acmart\relax}
\@ifundefined{KV@Hyp@keeppdfinfo}{}{\hypersetup{keeppdfinfo}}
\@ifundefined{@ACM@balancefalse}{}{\@ACM@balancefalse}
\renewcommand{\@mkauthors}{%
  \global\setbox\mktitle@bx=\vbox{%
    \unvbox\mktitle@bx\par\medskip
    \centering
    {\large\sffamily
    Dehua Zhu\textsuperscript{1}, Yajie Wang\textsuperscript{1}, Zheng Lu\textsuperscript{1}, Zhihan Zheng\textsuperscript{1},\\
    Zhenxuan Chang\textsuperscript{1}, Weizhi Meng\textsuperscript{2}, Liehuang Zhu\textsuperscript{1}, and Yu-an Tan\textsuperscript{1,*}\par}
    \smallskip
    {\small
    \textsuperscript{1}School of Cyberspace Science and Technology, Beijing Institute of Technology, Beijing 100081, China\\
    \texttt{\{zhudehua, wangyajie19, luzheng15, zhengzhihan, zhenxuan.chang, liehuangz, tan2008\}@bit.edu.cn}\\[3pt]
    \textsuperscript{2}Department of Computing and Communications, Lancaster University, Lancaster LA1 4YW, U.K.\\
    \href{mailto:weizhi.meng@ieee.org}{\texttt{weizhi.meng@ieee.org}}\\[3pt]
    \textsuperscript{*}Corresponding author: Yu-an Tan (\href{mailto:tan2008@bit.edu.cn}{\texttt{tan2008@bit.edu.cn}})\par}
    \smallskip
    {\normalsize October 1, 2026\par}
    {\small\itshape Preprint \textperiodcentered{} Version 2\par}
    \medskip}}
\makeatother

\hypersetup{pdfauthor={Dehua Zhu, Yajie Wang, Zheng Lu, Zhihan Zheng, Zhenxuan Chang, Weizhi Meng, Liehuang Zhu, Yu-an Tan},pdfkeywords={Steganalysis, Secret Recovery, Large-capacity Steganography},pdfpublisher={}}
\begin{document}
\title{SRS: From Detection to Secret Recovery in Image Steganalysis}

\author{Dehua Zhu}
\BITaffiliation
\email{zhudehua@bit.edu.cn}
\author{Yajie Wang}
\BITaffiliation
\email{wangyajie19@bit.edu.cn}
\author{Zheng Lu}
\BITaffiliation
\email{luzheng15@bit.edu.cn}
\author{Zhihan Zheng}
\BITaffiliation
\email{zhengzhihan@bit.edu.cn}
\author{Zhenxuan Chang}
\BITaffiliation
\email{zhenxuan.chang@bit.edu.cn}
\author{Weizhi Meng}
\Lancasteraffiliation
\email{weizhi.meng@ieee.org}
\author{Liehuang Zhu}
\BITaffiliation
\email{liehuangz@bit.edu.cn}
\author{Yu-an Tan}
\BITaffiliation
\email{tan2008@bit.edu.cn}

\renewcommand{\shortauthors}{Zhu et al.}
\authorsaddresses{}

\begin{abstract}

Large-capacity image steganography can hide an entire secret image in a stego image with little perceptual distortion, potentially enabling high-capacity covert communication through Web image-sharing platforms. However, existing image steganalysis is largely detection-oriented and provides limited capability to recover the embedded secret, restricting content-level analysis of such Web-based covert communication in digital forensics and cybercrime investigation. In this paper, we propose \textbf{S}ecret \textbf{R}ecovery \textbf{S}teganalysis (\textbf{SRS}) to recover secret images from stego images generated by unknown large-capacity image steganography models, extending image steganalysis from stego detection to secret recovery. SRS leverages the cross-model transferability of revealing networks to enable secret recovery using only a small number of secret–stego pairs, without access to the corresponding cover images or the target model’s architecture and parameters. Specifically, SRS uses a publicly available revealing network as a transferable prior to extract secret-related representations from target stego images and reconstructs the secret from these representations through a transformation network. Experiments on six steganography models and three datasets show that SRS can reconstruct secret images from unseen stego images with only 50 secret–stego pairs for training and recover recognizable secret content with as few as five pairs.
 Code is available \href{https://anonymous.4open.science/r/SRS/}{here}.
\end{abstract}

\begin{CCSXML}
<ccs2012>
   <concept>
       <concept_id>10002978.10003022.10003028</concept_id>
       <concept_desc>Security and privacy~Domain-specific security and privacy architectures</concept_desc>
       <concept_significance>500</concept_significance>
       </concept>
 </ccs2012>
\end{CCSXML}
\ccsdesc[500]{Security and privacy~Domain-specific security and privacy architectures}

\keywords{Steganalysis, Secret Recovery, Large-capacity Steganography}
\maketitle
\makeatletter
\@ifundefined{hyxmp@parse@acmart}{}{\let\hyxmp@parse@acmart\relax}
\@ifundefined{KV@Hyp@keeppdfinfo}{}{\hypersetup{keeppdfinfo}}
\@ifundefined{@ACM@balancefalse}{}{\@ACM@balancefalse}
\@ifundefined{hyxmp@pdfauthor}{}{%
  \global\let\hyxmp@pdfauthor\@pdfauthor
  \global\let\hyxmp@pdfkeywords\@pdfkeywords}
\makeatother

\section{Introduction}
Image steganography hides secret data in a cover image to produce a visually similar stego image, from which an authorized receiver can recover the secret using the corresponding revealing network \cite{jing2021hinet}. Recent large-capacity image steganography can embed an entire secret image in a single stego image with little perceptual distortion \cite{guan2022deepmih,ke2024stegformer}. While this capability supports legitimate applications such as copyright protection, privacy-preserving communication, and secure information sharing, it can also be abused for high-capacity covert communication through Web image-sharing platforms. Such misuse allows complete image content to be covertly disseminated through ordinary Web images, raising security concerns for Web content analysis, digital forensics, and cybercrime investigation.

\begin{figure}[t!]
    \centering
\includegraphics[width=\linewidth]{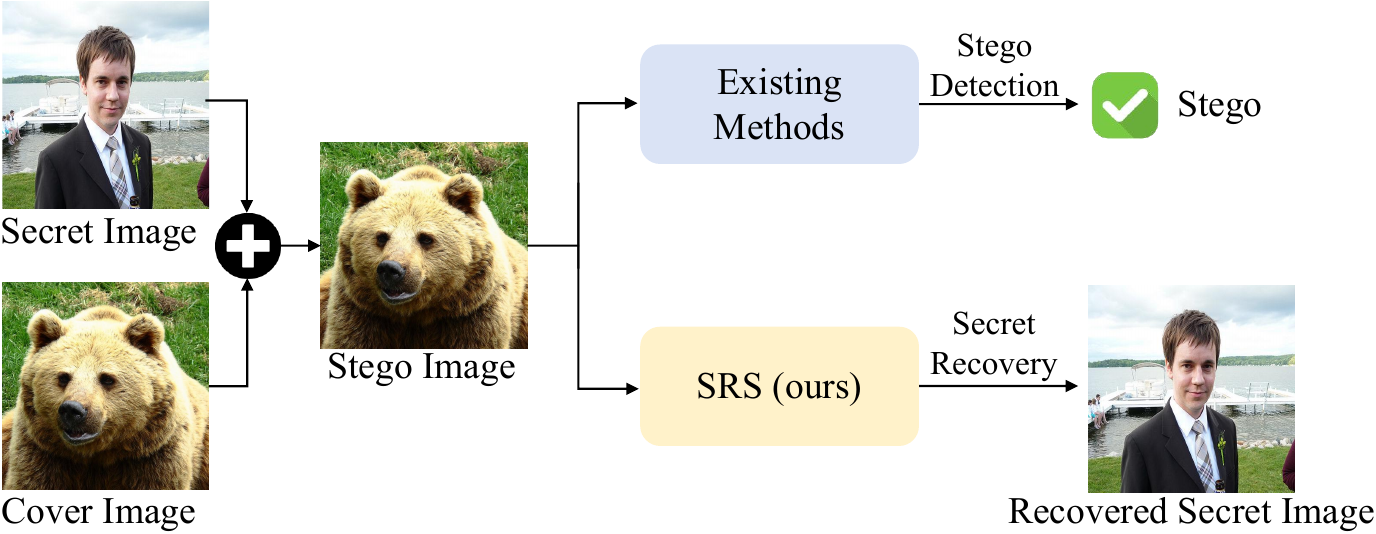}
\caption{Comparison between existing steganalysis methods and SRS. Existing methods primarily detect whether hidden data are present, while SRS aims to recover the secret images from unseen stego images.}
\label{fig1}
\end{figure}

Steganalysis provides an important defense against the misuse of image steganography. Existing methods are primarily designed for stego detection and can be broadly divided into hand-crafted feature-based and deep learning-based approaches. Early methods characterize statistical differences between cover and stego images using low-dimensional features \cite{avcibas2003steganalysis} or high-dimensional rich models \cite{tsteis}. More recent deep learning-based methods \cite{S-DFNet,wei2024color,hu2025mutual,ma2025eis,yenet,Srnet,sia} automatically learn discriminative representations from data and have substantially improved detection performance across increasingly complex steganographic schemes. Despite different feature representations and model architectures, these methods share the same primary objective: determining whether an image contains hidden information.

However, detecting a stego image reveals little about the hidden content itself. For Web-based covert communication, digital forensics, and cybercrime investigation, recovering the embedded secret can provide content-level information that is unavailable from a binary detection result and can support subsequent forensic analysis. This motivates a natural extension of image steganalysis from stego detection to secret recovery, as illustrated in Fig.~\ref{fig1}. Such recovery is challenging because the steganalyst typically has no access to the hiding and revealing networks of the target steganography model used in Web-based covert communication. The corresponding cover images are also usually unavailable, while collecting a large number of aligned secret--stego pairs is often impractical, making it difficult to train a target-specific recovery model from scratch.

To address this challenge, we propose \textbf{S}ecret \textbf{R}ecovery \textbf{S}te\-ga\-nal\-y\-sis. To the best of our knowledge, SRS is the first framework that extends image steganalysis from stego detection to secret recovery for unknown large-capacity image steganography models. We find that revealing networks exhibit nontrivial transferability in capturing secret-related signals. In particular, a revealing network trained for one model can still extract secret-related information from stego images generated by another model (see Sec. \ref{3.3}). We refer to this cross-model ability as \textit{signal extraction transferability}, which indicates that secret-related signal extraction is not strictly tied to a specific hiding--revealing pair. Based on this insight, we exploit transferable revealing priors from a publicly available revealing network to guide secret-related signal extraction, rather than learning the revealing process from scratch using limited paired data, enabling secret recovery from an unknown target model using only a small number of secret--stego pairs and without requiring the corresponding cover images.

To implement SRS, we construct a surrogate revealing pipeline consisting of a Stego Signal Extractor and a Transformation Network. The stego signal extractor is initialized from the publicly available revealing network and extracts secret-related representations from target stego images, while the transformation network maps these representations to the secret data. We further introduce a secret alignment loss to encourage the extracted representations to preserve information related to the corresponding secrets. Both components are jointly optimized using only a small number of secret--stego pairs, enabling the surrogate revealing pipeline to adapt to the target steganography model under limited supervision.

We evaluate SRS on six representative large-capacity image steganography models \cite{ke2024stegformer,jing2021hinet,weng2019high,baluja2017hiding,zhang2020udh,DAH} and three widely used datasets \cite{lin2014coco,russakovsky2015imagenet,div2k} under both closed- and open-set settings (see Sec. \ref{threat}). Experimental results demonstrate that SRS can recover high-quality secret images using only 50 secret--stego pairs and reconstruct recognizable secret content with as few as five pairs. We further evaluate SRS after stego images are transmitted through real-world platforms, including WeChat, QQ, and X, without platform-specific training. Notably, SRS achieves recovery quality comparable to the corresponding revealing networks even after lossy platform transmission. In addition, the extracted representations provide useful cues for downstream stego detection (see Sec. \ref{detection}). The main contributions of this paper are summarized as follows:

\begin{itemize}[leftmargin=*]
    \item We systematically investigate and validate \textit{signal extraction transferability}, demonstrating that revealing networks can extract secret-related signals across different large-capacity image stega\-nog\-ra\-phy models.
    \item We propose SRS, a secret recovery steganalysis framework that leverages publicly available revealing networks to recover secrets from unknown target models using only a few secret--stego pairs and without requiring the corresponding cover images.
    \item We evaluate SRS across six steganography models, three datasets, closed- and open-set settings, and real-world platform transmission, demonstrating effective few-shot secret recovery across models and Web image-sharing channels.
\end{itemize}

\section{Related Work}
\subsection{Image Steganography}
Image steganography conceals secret data within a cover image without raising suspicion. With the development of deep learning, large-capacity image steganography has emerged, enabling neural networks to embed substantial secret data into digital images. These methods are generally divided into coverless and cover-based models, depending on whether the cover image is altered.

Cover-based models mainly adopt two architectures. The first is the autoencoder architecture. Baluja \cite{baluja2017hiding} first used deep neural networks to hide a full-size color image within another, introducing an end-to-end framework that jointly optimizes the hiding and revealing networks. Weng et al. \cite{weng2019high} extended this to video steganography by modeling temporal residuals with CNNs. Recent work further improves capacity and security: DAH \cite{DAH} uses dense attention to adaptively allocate embedding regions, while UDH \cite{zhang2020udh} presents a universal framework for hiding multiple images with minimal distortion. The second is the INN-based architecture. HiNet \cite{jing2021hinet} employs invertible neural networks for lossless, simultaneous recovery of cover and secret images via bijective mapping. StegFormer \cite{ke2024stegformer} leverages transformers to model long-range dependencies, enhancing robustness and secret image fidelity.

Coverless models \cite{yu2023cross,DiffStega,huang2024robin} generate stego images directly using generative models, without modifying cover images. For instance, Cross \cite{yu2023cross} uses diffusion models and prompts as keys to translate secret images into stego images. However, the need to transmit keys with the stego image may draw attention.

In this work, we focus on cover-based large-capacity image steganography models.
\subsection{Image Steganalysis}
Image steganalysis aims to detect whether an image contains hidden information or is an unaltered cover, serving as a key defense against the misuse of steganography. Traditional methods \cite{fridrich2012rich,fridrich2002practical} rely on hand-crafted statistical features or rich models. For example, Fridrich et al.~\cite{fridrich2012rich} proposed Rich Models, which combine diverse residuals and co-occurrence matrices to form high-dimensional features, greatly improving detection accuracy. However, these methods depend heavily on feature selection and struggle with adaptive steganography.

With deep learning, CNN-based steganalysis methods \cite{xunet,yenet,Srnet,zhunet,sia,rjca,S-DFNet,hu2025mutual} have achieved state-of-the-art results by automatically learning hierarchical representations. Xu-Net~\cite{xunet} introduced a CNN with absolute activation and truncated linear units to better extract weak steganographic signals, outperforming generic CNNs. Ye-Net~\cite{yenet} incorporated SRM filters and selection-channel knowledge to enhance detection of subtle artifacts. SRNet~\cite{Srnet} used a deep residual architecture with unpooled convolutional blocks, enabling rich feature extraction and strong performance. Zhu-Net~\cite{zhunet} adopted depth-wise separable convolutions and multi-level pooling for efficient, accurate detection. SiaStegNet~\cite{sia} utilized a Siamese CNN to learn discriminative features via image pair comparison, improving detection through similarity learning. Butora and Bas~\cite{rjca} developed a size-independent CNN for RJCA steganalysis of high-quality JPEG images, using padding-free convolutions and statistical modeling of classifier logits to control false-positive rates across image sizes. S-DFNet \cite{S-DFNet}  introduced dual-path enhancement and fractal downsampling to strengthen noise residuals, achieving superior steganalysis performance.

Nevertheless, existing methods are limited to detection and cannot recover embedded secret data. In contrast, SRS enables secret data recovery from stego images produced by unknown models.

\section{Overview}
\subsection{Threat Model and Problem Formulation}
\label{threat}
\label{problem}

We consider a covert communication scenario where a sender and an intended receiver share a large-capacity image steganography model. Let $H_t$ and $R_t$ denote its hiding and revealing networks, respectively. Given a cover image $I_{\mathrm{cover}}$ and a secret image $I_{\mathrm{secret}}$, the sender generates a stego image using $H_t$, while the receiver reconstructs the secret using $R_t$:
\begin{equation}
\begin{gathered}
I_{\mathrm{stego}} = H_t(I_{\mathrm{cover}}, I_{\mathrm{secret}}), \\
R_t(I_{\mathrm{stego}}) \approx I_{\mathrm{secret}}.
\end{gathered}
\label{eq:stego_recovery}
\end{equation}

We adopt a setting analogous to known-message attacks in steganalysis~\cite{KMA,KMA2018}, where the steganalyst has access to a small number of secret--stego pairs from prior communications. However, the steganalyst cannot access or query the target hiding and revealing networks, and their architectures and parameters remain unknown. Moreover, since covert communication typically transmits stego images without their original covers, obtaining the corresponding cover images is difficult in practice. The steganalyst can also access pretrained revealing networks from other publicly available image steganography models, such as those released on GitHub. The goal is to recover secret images from previously unseen stego images.

We evaluate cross-model transferability under two settings defined by the training datasets of the target and publicly available steganography models. In the \textit{\textbf{closed-set setting}}, both models are trained on the same dataset, whereas in the \textit{\textbf{open-set setting}}, they are trained on different datasets. The target hiding and revealing networks remain inaccessible in both settings.

Formally, given $N$ secret--stego pairs
$\mathcal{P}=\{(I_{\mathrm{stego}}^{(i)}, I_{\mathrm{secret}}^{(i)})\}_{i=1}^{N}$,
we aim to learn a surrogate revealing pipeline $S_{\theta}$ that reconstructs the secret image from a previously unseen stego image:
\begin{equation}
\label{e3}
I_{\mathrm{recovery}} = S_{\theta}(I_{\mathrm{stego}}),
\end{equation}
where $I_{\mathrm{recovery}}$ denotes the reconstructed secret image and $\theta$ is optimized using $\mathcal{P}$ to minimize the discrepancy between the recovered and original secrets.

\subsection{Signal Extraction Transferability}
\label{3.3}

Large-capacity image steganography is designed to allow intended receivers to recover secret images using revealing networks trained with their corresponding hiding networks~\cite{jing2021hinet,ke2024stegformer}. This model-specific design suggests that a revealing network trained for one steganography model should fail to recover secrets embedded by another. Nevertheless, we find that revealing networks can still extract secret-related signals from stego images generated by other models, a property we term \textit{\textbf{signal extraction transferability}}.

\begin{figure}[t!]
\centering
\includegraphics[width=\linewidth]{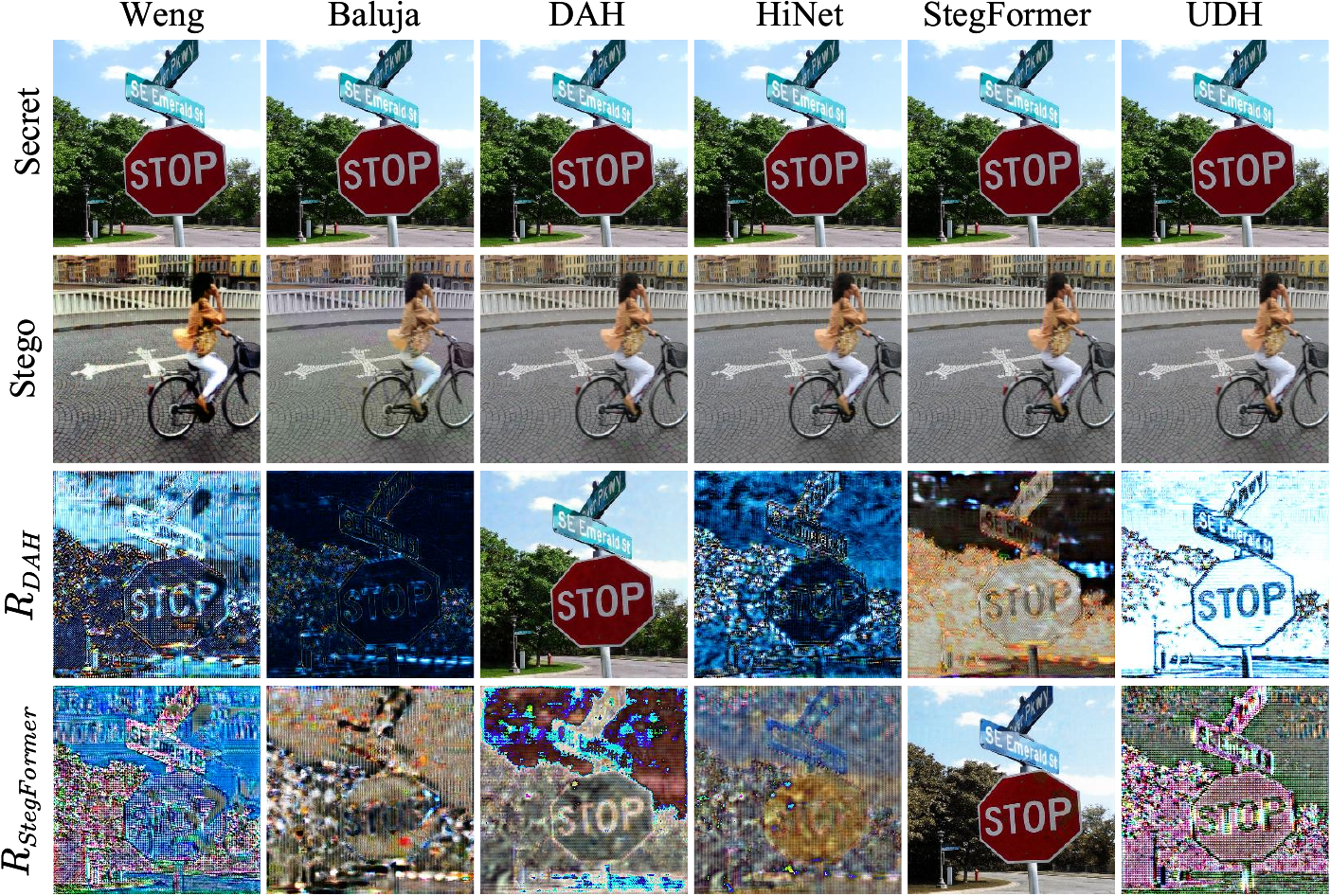}

\caption{Visualization of \textit{signal extraction transferability} across six large-capacity image steganography models. Each column corresponds to a different steganography model. From top to bottom, the rows show the secret images, stego images, and outputs of the DAH and StegFormer revealing networks, denoted by $R_{\mathrm{DAH}}$ and $R_{\mathrm{StegFormer}}$, respectively. Matched hiding--revealing pairs serve as references, while mismatched pairs illustrate cross-model signal extraction.}
\label{fig2cross}
\vspace{-8pt}
\end{figure}

To investigate signal extraction transferability, we apply the revealing networks of  DAH and StegFormer to stego images generated by six large-capacity image steganography models. Fig.~\ref{fig2cross} compares their outputs under matched and mismatched hiding--revealing pairs. Notably, even when applied to stego images generated by other models, the revealing networks retain recognizable structures of the embedded secrets in several cross-model combinations. This observation provides evidence of transferable secret-related signals and motivates the use of publicly available revealing networks as priors in SRS.

One possible explanation for this transferability lies in shared properties of the encoded signals and the representations learned by revealing networks. Prior work has shown that deep image steganography can exploit frequency differences between cover content and encoded secrets~\cite{zhang2020udh}. Meanwhile, revealing networks trained for secret reconstruction may learn transferable features that respond to similar secret-related patterns across models, consistent with feature transferability in deep neural networks~\cite{transfer,transnips,kondapaneni2025rsvc,tahir2025features}. To further examine whether the cross-model outputs reflect the embedded secret rather than the cover content, we independently vary the secret and cover images and analyze the resulting outputs. The results show greater sensitivity to changes in the secret than in the cover (see Sec.~\ref{5.2}).

\subsection{Overview of SRS}

\begin{figure}[t!]
\centering
\includegraphics[width=\linewidth]{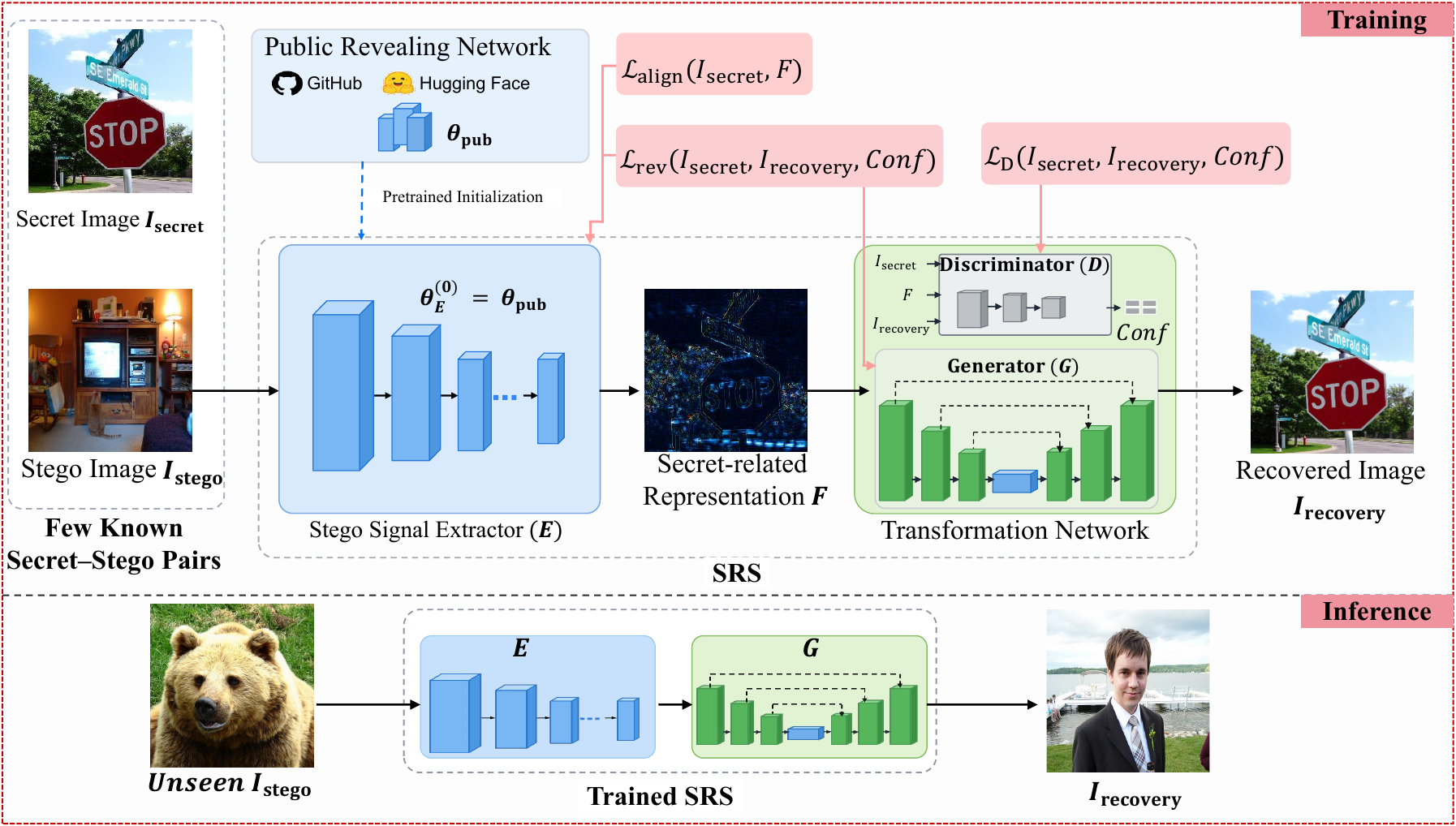}
\caption{Overview of the SRS framework. (a) Training: A publicly available revealing network from a different steganography model initializes the Stego Signal Extractor to extract secret-related representations. Using a few known secret--stego pairs, SRS optimizes the extractor and Transformation Network for secret recovery, with a discriminator providing adversarial supervision. (b) Inference: The trained SRS can recover secret images from unseen stego images.}
\label{fig3:Overview of SRS}
\end{figure}

Motivated by \textit{signal extraction transferability} (Sec.~\ref{3.3}), we develop SRS to recover secret images from stego images generated by unknown target models using only a few secret--stego pairs. As illustrated in Fig.~\ref{fig3:Overview of SRS}, SRS consists of two main components: a Stego Signal Extractor and a Transformation Network.

\textbf{Stego Signal Extractor.} We initialize the extractor with a revealing network from a publicly available steganography model to extract secret-related representations from target stego images. We further adapt the extractor using the available secret--stego pairs to strengthen the correspondence between the extracted representations and the secret images.

\textbf{Transformation Network.} The extracted representations contain secret-related information but may differ from the original secret images due to differences between the public and target steganography models. We therefore employ a transformation network to reconstruct secret images from these representations using limited paired data.

\section{Methodology}
\subsection{Stego Signal Extractor}
\label{4.1}

Recovering secret images requires extracting secret-related signals that are embedded within cover content and vary across steganography models. A straightforward approach is to compute the pixel-level residual $I_{\mathrm{stego}}-I_{\mathrm{cover}}$ to expose embedding changes. However, the corresponding cover images are difficult to obtain in practice, and the limited availability of secret--stego pairs makes it challenging to train a target-specific extractor from scratch.

To address these challenges, we initialize the Stego Signal Extractor $E$ with a publicly available revealing network $R_{\mathrm{pub}}$, leveraging the \textit{signal extraction transferability} established in Sec.~\ref{3.3}. Specifically, $E$ inherits the pretrained parameters of $R_{\mathrm{pub}}$ and extracts secret-related representations from target stego images:
\begin{equation}
\begin{gathered}
\theta_E^{(0)} = \theta_{\mathrm{pub}}, \\
F = E_{\theta_E}(I_{\mathrm{stego}}),
\end{gathered}
\end{equation}
where $\theta_{\mathrm{pub}}$ denotes the pretrained parameters of $R_{\mathrm{pub}}$, and $F$ is the extracted secret-related representation. We further adapt $E$ using the available secret--stego pairs to improve the correspondence between $F$ and the secret image, as detailed in Sec.~\ref{4.3}.

\subsection{Transformation Network}
\label{4.2}

Although the Stego Signal Extractor preserves secret-related information in the extracted representations $F$, these representations may differ substantially from the original secret images, as shown in Fig.~\ref{fig2cross}. We therefore introduce a Transformation Network $G$ to reconstruct the secret image $I_{\mathrm{secret}}$ from $F$. Since $F$ already retains secret-related structures, $G$ focuses on mapping these representations to secret images rather than learning secret extraction from scratch, reducing the learning burden under limited paired supervision. We formulate this mapping as a paired image-to-image (I2I) translation task and adopt a conditional generative adversarial network (cGAN)~\cite{mirza2014conditional,isola2017image,gong20242}. The generator $G$ maps $F$ to the recovered secret image:
\begin{equation}
I_{\mathrm{recovery}} = G(F).
\end{equation}
Conditioned on $F$, the discriminator $D$ distinguishes real secret images from those reconstructed by $G$. The corresponding training objectives are detailed in Sec.~\ref{4.3}.\newline
\textbf{Generator Architecture.} We adopt a U-Net~\cite{unet} architecture (Table~\ref{tab:G_arch}), which is well suited to paired I2I translation with spatially aligned inputs and outputs~\cite{isola2017image}. Its encoder--decoder structure captures hierarchical features, while skip connections propagate spatial information retained in $F$, such as edges and contours, to the decoder, facilitating the reconstruction of fine-grained details.\newline
\textbf{Discriminator Architecture.} We employ a PatchGAN~\cite{isola2017image} discriminator (Table~\ref{D_arh}) that evaluates local image patches rather than producing a single image-level prediction. The discriminator takes the concatenation of $F$ and either the original secret image $I_{\mathrm{secret}}$ or the recovered image $G(F)$ as input. Its patch-level predictions provide adversarial supervision for reconstructing local image details.

\subsection{Loss Function and Training Strategy}
\label{4.3}

We train SRS using three loss functions: a secret alignment loss for adapting the Stego Signal Extractor, a revealing loss for secret reconstruction, and a discriminator loss for adversarial training.\newline
\textbf{Secret Alignment Loss.} Although the pretrained revealing network provides transferable secret-related representations, its outputs may differ from the secret images embedded by the target model. To adapt the extractor with limited paired data, we minimize the squared L2 discrepancy between the extracted representation $F$ and the corresponding secret image $I_{\mathrm{secret}}$:
\begin{align}
\mathcal{L}_{\mathrm{align}}
=
\mathbb{E}_{F,I_{\mathrm{secret}}}
\left[
\left\|F-I_{\mathrm{secret}}\right\|_2^2
\right].
\end{align}
\textbf{Revealing Loss.} To improve secret reconstruction, we follow conditional image-to-image translation~\cite{isola2017image} and combine an adversarial loss with an L1 reconstruction loss:
\begin{align}
\label{equ9}
\mathcal{L}_{\mathrm{rev}}
&= -\mathbb{E}_{F}
\left[\log D(F,G(F))\right] \nonumber \\
&\quad + \lambda\mathbb{E}_{F,I_{\mathrm{secret}}}
\left[
\left\|G(F)-I_{\mathrm{secret}}\right\|_1
\right],
\end{align}
where $\lambda$ balances the adversarial and reconstruction terms. The adversarial term encourages realistic secret-image reconstruction conditioned on $F$, while the L1 term penalizes pixel-level reconstruction errors.\newline
\textbf{Discriminator Loss.} We train the discriminator $D$ to distinguish real pairs $(F,I_{\mathrm{secret}})$ from generated pairs $(F,G(F))$ using:
\begin{align}
\mathcal{L}_{D}
&= -\mathbb{E}_{F,I_{\mathrm{secret}}}
\left[
\log D(F,I_{\mathrm{secret}})
\right] \nonumber \\
&\quad -\mathbb{E}_{F}
\left[
\log\left(1-D(F,G(F))\right)
\right].
\end{align}
For the PatchGAN discriminator, the adversarial losses are aggregated over patch-level predictions.\newline
\textbf{Training Strategy.} We adopt a four-step alternating optimization strategy that sequentially updates $D$, $E$, and $G$, followed by a joint update of $E$ and $G$. The detailed training procedure is provided in Appendix~\ref{app:training}.

\section{Experiments}
\subsection{Experimental Setup}
\label{exper_set}

\begingroup\emergencystretch=1.2em
\textbf{Datasets and Settings.} We conduct experiments on three widely used datasets: COCO~\cite{lin2014coco}, DIV2K~\cite{div2k}, and ImageNet~\cite{russakovsky2015imagenet}. We randomly select 10,000 images from COCO, 1,000 from DIV2K, and 20,000 from ImageNet, and resize all images to $256\times256$. Each dataset is equally divided into training and testing sets without image overlap. Cover--secret pairs are constructed by selecting two distinct images within each split, yielding $5{,}000\times4{,}999$, $500\times499$, and $10{,}000\times9{,}999$ possible ordered pairs for COCO, DIV2K, and ImageNet, respectively. We randomly sample the required pairs for training and testing from their respective splits. All images are stored in PNG format before platform transmission. Following Sec.~\ref{threat}, the target and publicly available steganography models are trained on the same dataset in the closed-set setting and on different datasets in the open-set setting.\newline
\textbf{Implementation Details.} We use the AdamW optimizer with its default hyperparameters, except for the learning rate, which is initialized at $10^{-4}$ and halved every 50 epochs. SRS is trained for up to 1,000 epochs, with the reconstruction weight $\lambda$ set to 110 (see Appendix~\ref{canshu}). Each experiment is repeated five times, and we report the mean performance across the five runs.\newline
\textbf{Evaluation Metrics.} We evaluate secret image recovery using Peak Signal-to-Noise Ratio (PSNR) and Structural Similarity Index (SSIM)~\cite{msepnsr}, following prior image steganography studies~\cite{baluja2017hiding,jing2021hinet}. Higher values indicate better recovery quality. For the auxiliary stego detection task, we report accuracy (Acc) and F1 score.\newline
\textbf{Target and Publicly Available Models.} We select six representative large-capacity steganography models, including four autoencoder-based models: Baluja \cite{baluja2017hiding}, Weng \cite{weng2019high}, UDH \cite{zhang2020udh}, and DAH \cite{DAH}; and two INN-based models: HiNet \cite{jing2021hinet} and StegFormer \cite{ke2024stegformer}. All implementations are obtained from GitHub repositories\footnote{https://github.com/albblgb/Hiding-images-within-images}\footnote{https://github.com/ChaoningZhang/Universal-Deep-Hiding}\footnote{https://github.com/zhangle408/Deep-adaptive-hiding-network}\footnote{https://github.com/TomTomTommi/HiNet}\footnote{https://github.com/aoli-gei/StegFormer}. We retrain these models on each dataset, as detailed in Appendix~\ref{retrain}. For each experiment, one model is designated as the publicly available model, while the remaining five are used in turn as the target model.\newline
\textbf{Real-World Platform Transmission.} We evaluate SRS on stego images transmitted through WeChat, QQ, and X. All stego images are uploaded in PNG format, and the same test samples are used across platforms. We evaluate both original-image transmission and platform-induced compression, without platform-specific training.\newline
\textbf{Benchmarks.} Existing image steganalysis methods primarily focus on stego detection rather than secret recovery. We therefore select Pix2Pix~\cite{isola2017image}, a representative I2I translation method, as the recovery baseline and train it using the same limited secret--stego pairs as SRS. While recent SOTA I2I methods~\cite{I2I1,i2i2,i2i3,i2i4} often rely on large-scale training data or pretrained generative models, their training requirements differ from our few-shot setting, making direct comparisons under their original protocols less informative. For the auxiliary stego detection task, we compare SRS with representative steganalysis methods, including YeNet~\cite{yenet}, SRNet~\cite{Srnet}, S-DFNet~\cite{S-DFNet}, SiaStegNet~\cite{sia}, and ResNet50~\cite{resnet}.\par\endgroup

\begin{table*}[t!]
\centering
\caption{Closed-set secret image recovery results on COCO and DIV2K}
\label{tab:closeset_comparison}

\begingroup
\normalsize
\renewcommand{\arraystretch}{0.85}

\resizebox{\textwidth}{!}{%
\begin{tabular}{|c|c|c|cc|cc|cc|cc|cc|cc|cc|}
\hline
\multirow{3}{*}{Methods} & \multirow{3}{*}{$R_\mathrm{pub}$} & \multirow{3}{*}{Datasets}
    & \multicolumn{12}{c|}{Target Models}
    & \multicolumn{2}{c|}{\multirow{2}{*}{Average}} \\
\cline{4-15}
& & & \multicolumn{2}{c|}{Weng}
    & \multicolumn{2}{c|}{Baluja}
    & \multicolumn{2}{c|}{DAH}
    & \multicolumn{2}{c|}{HiNet}
    & \multicolumn{2}{c|}{StegFormer}
    & \multicolumn{2}{c|}{UDH}
    & \multicolumn{2}{c|}{} \\
\cline{4-17}

& & & PSNR$\uparrow$ & SSIM$\uparrow$
  & PSNR$\uparrow$ & SSIM$\uparrow$
  & PSNR$\uparrow$ & SSIM$\uparrow$
  & PSNR$\uparrow$ & SSIM$\uparrow$
  & PSNR$\uparrow$ & SSIM$\uparrow$
  & PSNR$\uparrow$ & SSIM$\uparrow$
  & PSNR$\uparrow$ & SSIM$\uparrow$ \\
\hline

\multirow{2}{*}{Receiver} & \multirow{2}{*}{--}
  & COCO     & 19.49 & 0.8341 & 20.76 & 0.8453 & 26.03 & 0.8955 & 29.91 & 0.9168 & 31.71 & 0.9133 & 24.59 & 0.8898 & 25.42 & 0.8825 \\
  & & DIV2K    & 21.15 & 0.8442 & 21.46 & 0.8486 & 27.44 & 0.9016 & 31.32 & 0.9285 & 34.89 & 0.9536 & 24.85 & 0.8979 & 26.85 & 0.8957 \\
\hline

\multirow{2}{*}{Pix2Pix} & \multirow{2}{*}{--}
  & COCO     & 10.59 & 0.1347 & 14.09 & 0.6014 & 10.71 & 0.1374 & 9.86 & 0.1134 & 9.12 & 0.1203 & 8.96 & 0.1431 & 10.56 & 0.2084 \\
  & & DIV2K    & 10.58 & 0.3247 & 14.24 & 0.6102 & 12.29 & 0.3059 & 9.44 & 0.1994 & 9.33 & 0.1952 & 10.41 & 0.2098 & 11.05 & 0.3075 \\
\hline

\multirow{12}{*}{\textbf{SRS}}
& \multirow{2}{*}{Weng}
  & COCO     & -- & -- & 18.72 & 0.6876 & 23.66 & 0.8250 & 22.67 & 0.7617 & 18.39 & 0.5932 & 21.54 & 0.7061 & 21.00 & 0.7147 \\
  & & DIV2K    & -- & -- & 19.57 & 0.7222 & 24.42 & 0.8828 & 23.63 & 0.8151 & 19.29 & 0.6216 & 22.31 & 0.7481 & 21.84 & 0.7580 \\
\cline{2-17}

& \multirow{2}{*}{Baluja}
  & COCO     & 16.10 & 0.7181 & -- & -- & \textbf{24.98} & \textbf{0.8588} & 20.81 & 0.7686 & 23.31 & 0.8016 & 21.73 & 0.7391 & 21.39 & 0.7772 \\
  & & DIV2K    & 17.06 & 0.7607 & -- & -- & \textbf{25.68} & 0.9032 & 21.73 & 0.8165 & 24.14 & 0.8585 & 22.57 & 0.7702 & 22.24 & 0.8218 \\
\cline{2-17}

& \multirow{2}{*}{DAH}
  & COCO     & 17.58 & 0.7674 & 19.69 & 0.7942 & -- & -- & 26.54 & 0.8777 & 25.32 & 0.8458 & \textbf{22.47} & \textbf{0.7649} & \textbf{22.32} & 0.8100 \\
  & & DIV2K    & 18.39 & 0.7881 & \textbf{20.47} & 0.8326 & -- & -- & 27.26 & 0.9019 & 25.43 & 0.8723 & \textbf{23.29} & \textbf{0.7900} & 22.97 & 0.8370 \\
\cline{2-17}

& \multirow{2}{*}{HiNet}
  & COCO     & 17.31 & 0.7460 & \textbf{19.73} & 0.7720 & 23.65 & 0.7934 & -- & -- & \textbf{27.05} & \textbf{0.8786} & 22.14 & 0.7539 & 21.98 & 0.7888 \\
  & & DIV2K    & 18.28 & 0.7893 & 19.90 & 0.7979 & 24.24 & 0.8551 & -- & -- & \textbf{28.01} & \textbf{0.9182} & 23.14 & 0.7843 & 22.71 & 0.8290 \\
\cline{2-17}

& \multirow{2}{*}{StegFormer}
  & COCO     & \textbf{17.83} & \textbf{0.7810} & 19.30 & 0.7998 & 21.56 & 0.8091 & \textbf{26.94} & \textbf{0.8977} & -- & -- & 21.77 & 0.7181 & 21.48 & 0.8011 \\
  & & DIV2K    & \textbf{18.79} & \textbf{0.8244} & 19.27 & 0.7684 & 22.43 & 0.8587 & \textbf{27.91} & \textbf{0.9104} & -- & -- & 22.75 & 0.7784 & 22.23 & 0.8281 \\
\cline{2-17}

& \multirow{2}{*}{UDH}
  & COCO     & 17.67 & 0.7693 & 19.63 & \textbf{0.8240} & 24.75 & 0.8448 & 24.48 & 0.8424 & 25.08 & 0.8429 & -- & -- & \textbf{22.32} & \textbf{0.8247} \\
  & & DIV2K    & 18.48 & 0.8073 & 20.43 & \textbf{0.8483} & 25.64 & \textbf{0.9034} & 25.17 & 0.8881 & 26.03 & 0.8810 & -- & -- & \textbf{23.15} & \textbf{0.8656} \\
\hline
\end{tabular}%
}
\endgroup
\end{table*}

\begin{table*}[t!]
\centering
\caption{Open-set secret image recovery results on DIV2K with public model trained on ImageNet}
\label{tab:openset_performance}

\begingroup
\renewcommand{\arraystretch}{0.85}

\normalsize
\resizebox{\textwidth}{!}{%
\begin{tabular}{|c|c|cc|cc|cc|cc|cc|cc|cc|}
\hline
\multirow{3}{*}{Methods} & \multirow{3}{*}{$R_\mathrm{pub}$}
    & \multicolumn{12}{c|}{Target Models}
    & \multicolumn{2}{c|}{\multirow{2}{*}{Average}} \\
\cline{3-14}
& & \multicolumn{2}{c|}{Weng}
  & \multicolumn{2}{c|}{Baluja}
  & \multicolumn{2}{c|}{DAH}
  & \multicolumn{2}{c|}{HiNet}
  & \multicolumn{2}{c|}{StegFormer}
  & \multicolumn{2}{c|}{UDH}
  & \multicolumn{2}{c|}{} \\
\cline{3-16}

& & PSNR$\uparrow$ & SSIM$\uparrow$
  & PSNR$\uparrow$ & SSIM$\uparrow$
  & PSNR$\uparrow$ & SSIM$\uparrow$
  & PSNR$\uparrow$ & SSIM$\uparrow$
  & PSNR$\uparrow$ & SSIM$\uparrow$
  & PSNR$\uparrow$ & SSIM$\uparrow$
  & PSNR$\uparrow$ & SSIM$\uparrow$ \\
\hline

\multirow{6}{*}{\textbf{SRS}}
& Weng
& -- & --
& 18.94 & 0.7856
& 24.25 & 0.8306
& 21.27 & 0.7501
& 19.43 & 0.6017
& 21.47 & 0.7148
& 21.07 & 0.7366 \\

& Baluja
& 15.97 & 0.7352
& -- & --
& 24.24 & \textbf{0.8692}
& 20.87 & 0.7911
& 18.68 & 0.6223
& 21.88 & 0.7227
& 20.33 & 0.7481 \\

& DAH
& 15.58 & 0.7057
& 19.44 & \textbf{0.8261}
& -- & --
& 21.79 & 0.7331
& 19.11 & 0.6369
& \textbf{23.69} & \textbf{0.8619}
& 19.92 & 0.7527 \\

& HiNet
& 16.60 & 0.7005
& 18.68 & 0.6403
& 22.96 & 0.7789
& -- & --
& 18.79 & \textbf{0.6855}
& 21.54 & 0.6960
& 19.71 & 0.7002 \\

& StegFormer
& \textbf{17.74} & \textbf{0.7550}
& 16.95 & 0.7697
& 22.47 & 0.8262
& \textbf{27.17} & \textbf{0.9021}
& -- & --
& 21.89 & 0.7252
& 21.24 & \textbf{0.7956} \\

& UDH
& 17.53 & 0.7471
& \textbf{19.49} & 0.8106
& \textbf{24.66} & 0.8398
& 23.68 & 0.8350
& \textbf{21.81} & 0.6798
& -- & --
& \textbf{21.43} & 0.7825 \\

\hline
\end{tabular}%
}
\endgroup
\end{table*}

\subsection{Analysis of Signal Extraction Transferability}
\label{5.2}
To quantitatively evaluate signal extraction transferability, we examine how revealing-network outputs respond to variations in cover and secret images. We conduct closed-set experiments on COCO, with all six steganography models trained on this dataset. For each hiding network, we construct two experimental settings: (1) Fixed Secret, Varying Cover (FSVC), where one secret image is embedded into 1,000 distinct cover images; and (2) Fixed Cover, Varying Secret (FCVS), where 1,000 distinct secret images are embedded into one cover image. Each setting yields 6,000 stego images across the six hiding networks. We apply all six revealing networks to the stego images generated by each hiding network, resulting in 36 hiding--revealing combinations, including six matched and 30 mismatched pairs. For each combination, we measure the consistency of the 1,000 revealing outputs using average pairwise cosine similarity and L2 distance, where higher cosine similarity and lower L2 distance indicate greater consistency.
\begin{figure}[t!]
    \centering
    \includegraphics[width=\columnwidth]{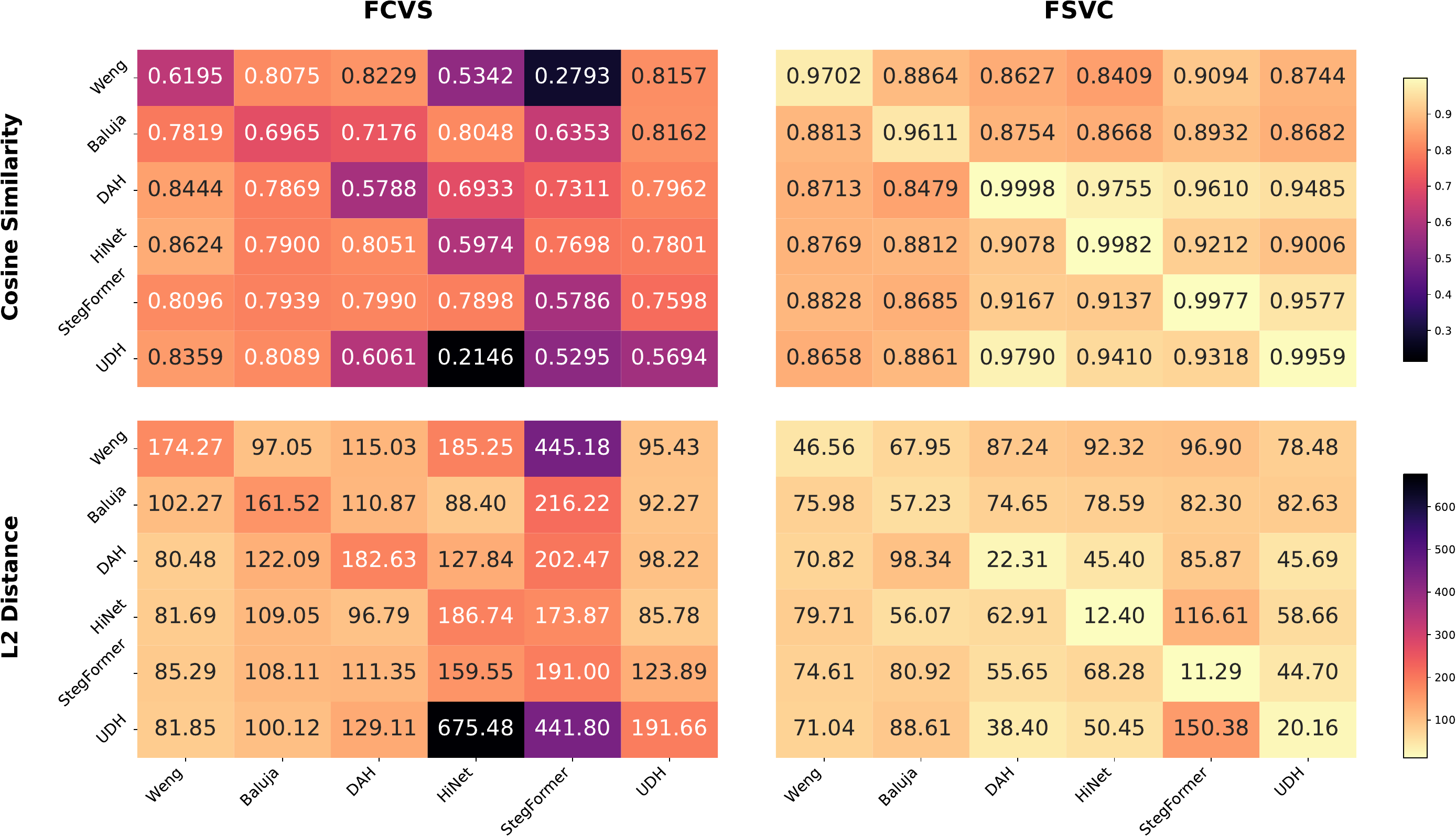}
    \caption{Quantitative analysis of \textit{signal extraction transferability} across different steganography models. In each subplot, the vertical axis represents the hiding networks and the horizontal axis represents the revealing networks.}
    \label{heatmap}
    \vspace{-12pt}
\end{figure}
As shown in Fig.~\ref{heatmap}, the revealing outputs exhibit substantially higher consistency under FSVC than FCVS. For matched hiding--revealing pairs, FSVC reduces the average L2 distance by 58.3\% and increases cosine similarity by 29.2\% compared with FCVS. Similar trends are observed for mismatched pairs, with a 52.3\% reduction in L2 distance and a 23.7\% increase in cosine similarity. These results indicate that revealing-network outputs are more sensitive to changes in the secret image than to variations in the cover image. Importantly, this behavior persists across mismatched hiding--revealing pairs, providing quantitative evidence of \textit{signal extraction transferability} and supporting the use of publicly available revealing networks for secret-related signal extraction.

\subsection{Recovery Performance Comparison}
\label{5.3}
We evaluate SRS under both closed-set and open-set settings. For each target model, the steganalyst uses only 50 secret--stego pairs for training and 5,000 unseen pairs for testing. Since the publicly available and target models are distinct, the diagonal entries are excluded from the comparison. We also report the performance of the corresponding target revealing network, denoted as \textit{Receiver}, to provide a reference for secret recovery quality.

\noindent\textbf{Closed-set Results.}
We first evaluate SRS on COCO and DIV2K, where the target and publicly available models are trained on the same dataset. We compare SRS with Pix2Pix, which is trained using the same 50 target secret--stego pairs. As shown in Table~\ref{tab:closeset_comparison}, SRS outperforms Pix2Pix in both PSNR and SSIM for all 30 combinations of publicly available and target models on each dataset. Across different publicly available revealing networks, the average PSNR of SRS ranges from 21.00 to 22.32 dB on COCO and from 21.84 to 23.15 dB on DIV2K. UDH yields the best overall performance as the publicly available model, achieving 22.32 dB PSNR and 0.8247 SSIM on COCO and 23.15 dB PSNR and 0.8656 SSIM on DIV2K. Over the same five target models, SRS improves PSNR by 11.45 dB and 11.97 dB over Pix2Pix, while SSIM increases from 0.2214 to 0.8247 on COCO and from 0.3271 to 0.8656 on DIV2K. Compared with the corresponding \textit{Receiver}, SRS exhibits average PSNR gaps of 3.26 dB and 4.10 dB, with SSIM gaps of only 0.0563 and 0.0297 on COCO and DIV2K, respectively, retaining 93.6\% and 96.7\% of the Receiver's SSIM.

\begin{figure}[t!]
\centering
\includegraphics[width=\linewidth]{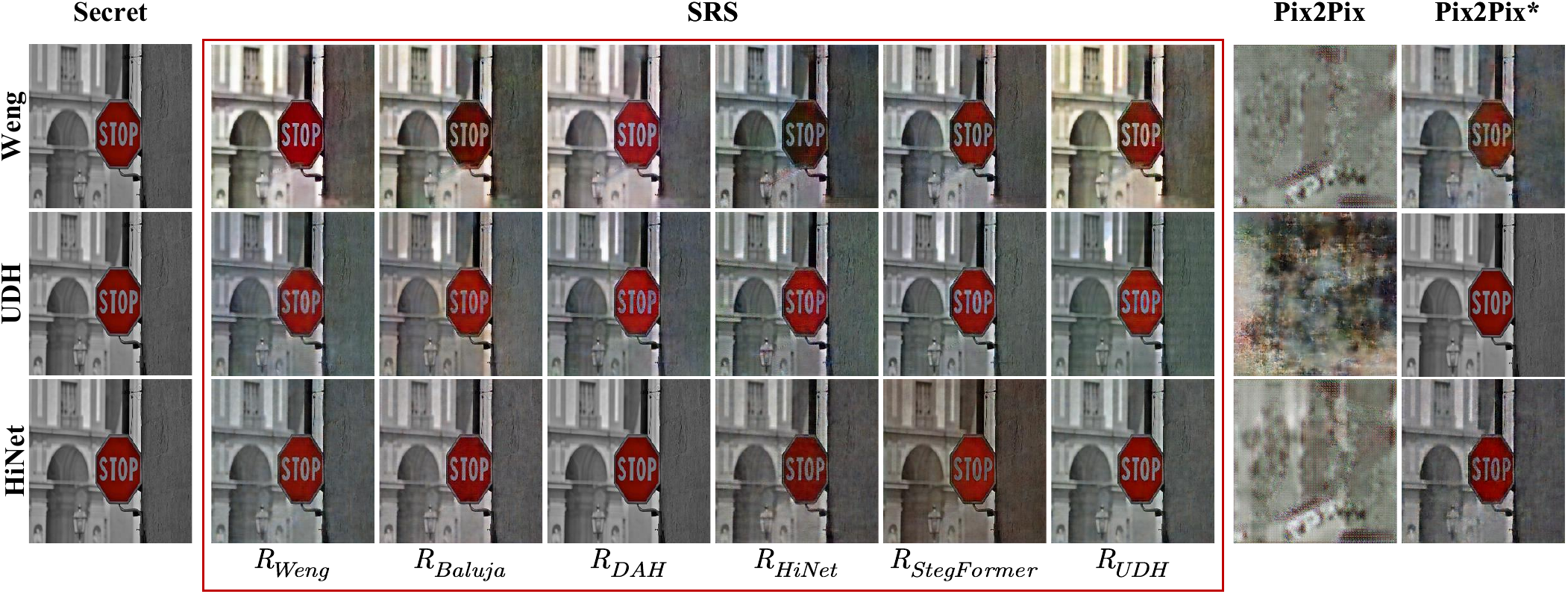}
\caption{Qualitative comparison of secret image recovery on COCO for three target models (Weng, UDH, and HiNet). Columns show the ground-truth secret images, SRS initialized with different revealing networks ($R_x$ denotes the revealing network of model $x$), Pix2Pix (50 training pairs), and Pix2Pix* (2,000 training pairs).}
\label{Qualitative results of secret image recovery on COCO}
\vspace{-8pt}
\end{figure}

Fig.~\ref{Qualitative results of secret image recovery on COCO} further presents qualitative results for three target models (Weng, UDH, and HiNet). SRS recovers recognizable secret images with clear structural details using only 50 training pairs. Pix2Pix* produces more recognizable results when trained with 2,000 pairs, further illustrating the importance of paired-data availability for direct stego-to-secret reconstruction.

\noindent\textbf{Open-set Results.}
We further evaluate SRS when the target models are trained on DIV2K and the publicly available models on ImageNet. As shown in Table~\ref{tab:openset_performance}, SRS achieves average PSNR values ranging from 19.71 to 21.43 dB and SSIM values from 0.7002 to 0.7956 across different publicly available revealing networks. Using UDH yields the highest average PSNR of 21.43~dB with 0.7825 SSIM, while StegFormer achieves the highest average SSIM of 0.7956 with 21.24 dB PSNR. Compared with the best closed-set result on DIV2K, the best open-set PSNR decreases by 1.72 dB, from 23.15 to 21.43~dB. These results show that SRS retains secret recovery capability even when the publicly available and target models are trained on different datasets.

\begin{figure}[t!]
    \centering
    \includegraphics[width=\linewidth]{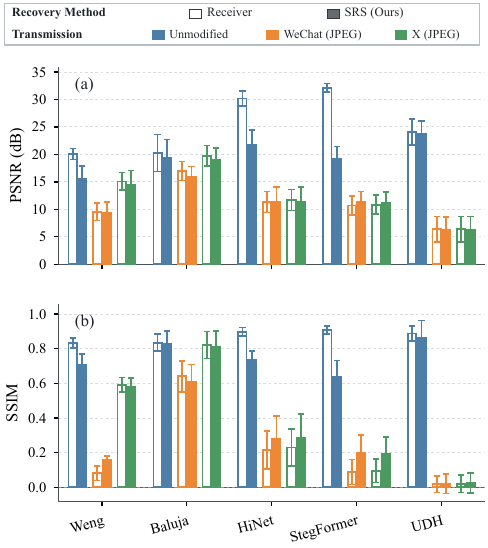}
    \caption{Secret image recovery performance after real-world platform transmission under the open-set setting. (a) PSNR and (b) SSIM of the target revealing networks (Receiver) and SRS on unmodified PNG stego images and images JPEG-compressed by WeChat or X. QQ and WeChat's original-image mode are omitted because  they preserve pixel values.}
    \label{fig:social_media_recovery}
    \vspace{-12pt}
\end{figure}

\noindent\textbf{Real-World Platform Transmission Results.}
Following the open-set setting described above, we use ImageNet-trained DAH as the publicly available model and five DIV2K-trained models as targets. We evaluate secret recovery after transmitting the same PNG stego images through WeChat, QQ, and X, using the corresponding target revealing networks as references. SRS is trained on 50 original secret--stego pairs without platform-specific adaptation. Under the tested settings, QQ and WeChat's original-image mode preserve the stego image pixels, whereas WeChat's compressed-image mode and X introduce JPEG compression. As shown in Fig.~\ref{fig:social_media_recovery}, SRS achieves recovery quality comparable to the corresponding Receiver for Baluja and Weng after X transmission, while both methods suffer substantial degradation on HiNet, StegFormer, and UDH. These results show that SRS can recover secret images after lossy platform transmission, with recovery quality depending on the robustness of the target steganography model.

\subsection{Stego Detection Enhancement}
\label{detection}
\begin{figure}[t!]
    \centering
    \includegraphics[width=0.9\linewidth]{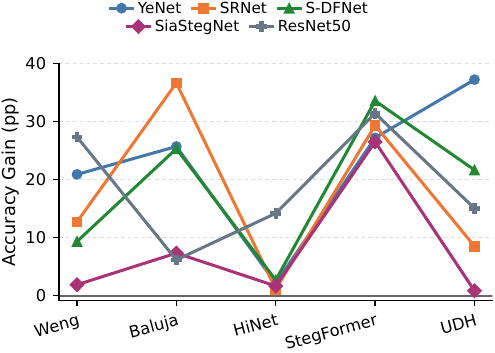}
    \caption{Detection accuracy gains of five steganalysis models using SRS-derived features on COCO with 20 cover--stego training pairs. Gains are measured in percentage points (pp) as $\Delta \mathrm{Acc} = (\mathrm{Acc}_{\mathrm{SRS}} - \mathrm{Acc}_{\mathrm{Original}}) \times 100$.}
    \label{detection_gain}
    \vspace{-8pt}
\end{figure}

We further examine whether the Stego Signal Extractor of SRS benefits stego detection. Unlike the recovery setting, this experiment follows the standard detection protocol with cover--stego pairs. Here, the extractor is initialized from the revealing network of ImageNet-trained DAH and kept frozen without target-specific adaptation. Its outputs on both cover and stego images replace the raw inputs of five detectors, YeNet, SRNet, S-DFNet, SiaStegNet, and ResNet50, yielding their SRS-enhanced counterparts (e.g., SRS-YeNet). For each target model, both versions are trained on 20 cover--stego pairs from COCO and evaluated on 5,000 unseen pairs. As shown in Fig.~\ref{detection_gain} and Table~\ref{tab:de_comparison}, SRS improves detection accuracy in all 25 detector--target combinations, with gains of 26.54--33.60 percentage points on StegFormer and up to 37.26 points for YeNet on UDH. Since the extractor uses no target-specific information, these gains can be attributed to transferable revealing priors.


\begin{figure}[t!]
\centering
\includegraphics[width=\linewidth]{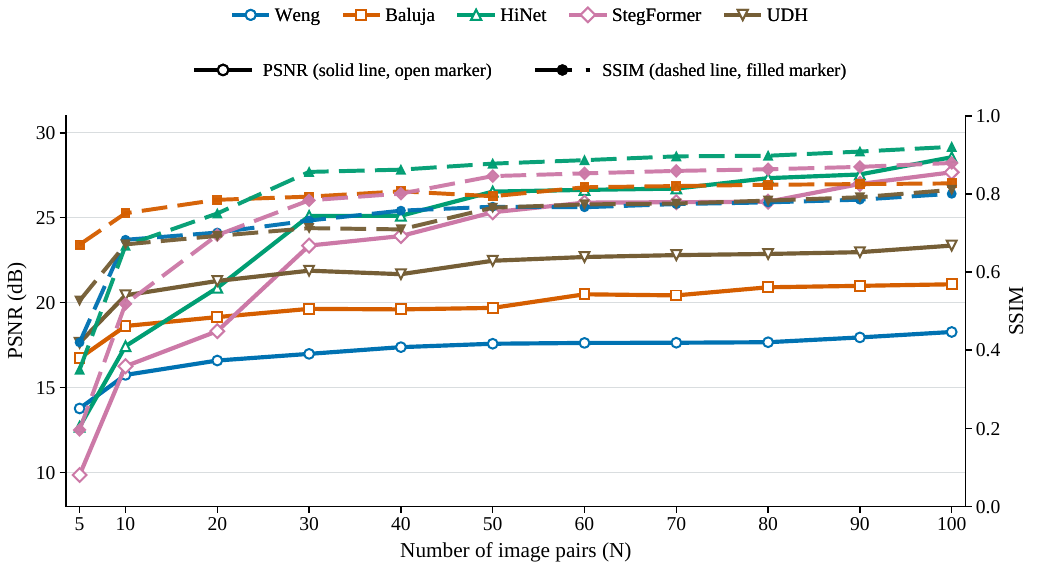}
\caption{Open-set recovery results of SRS on COCO with different numbers of training pairs ($N$).}
\label{fig:num_pairs}
\vspace{-10pt}
\end{figure}

\subsection{Impact of the Number of Secret--Stego Pairs}
\label{5.5}
To evaluate the sample efficiency of SRS, we vary the number of training secret--stego pairs $N$ from 5 to 100 under the open-set setting. We use DAH trained on ImageNet as the publicly available model and COCO-trained steganography models as targets. For each target model, we evaluate recovery performance on 5,000 unseen secret--stego pairs.

As shown in Fig.~\ref{fig:num_pairs}, recovery performance improves with increasing $N$, with the largest gains observed between 5 and 30 pairs. For HiNet, PSNR increases from approximately 12.5 dB at $N=5$ to over 25 dB at $N=30$, while further improvements become smaller beyond 50 pairs. These results indicate that SRS benefits substantially from additional training pairs at small sample sizes, with diminishing gains as more pairs become available.

Notably, SRS can recover recognizable secret content even with only five training pairs. At $N=5$, SSIM exceeds 0.5 for most target models, increasing to above 0.7 at $N=10$. Fig.~\ref{fig:visualstege} further illustrates the recovery results for StegFormer, where the main content of the secret image is recognizable with five pairs and becomes clearer with ten or more pairs. These findings demonstrate the effectiveness of SRS for secret recovery under limited paired supervision.

\begin{table*}[t!]
\centering
\caption{Closed-set ablation results of SRS on COCO using DAH as the publicly available model}
\label{tab:ablation_module}

\begingroup
\renewcommand{\arraystretch}{1.01}

\resizebox{\textwidth}{!}{%
\begin{tabular}{|c|c|cc|cc|cc|cc|cc|cc|}
\hline
    \multirow{3}{*}{} & \multirow{3}{*}{Methods}
    & \multicolumn{10}{c|}{Target Models}
    & \multicolumn{2}{c|}{\multirow{2}{*}{Average}} \\
\cline{3-12}
  & & \multicolumn{2}{c|}{Weng}
  & \multicolumn{2}{c|}{Baluja}
  & \multicolumn{2}{c|}{HiNet}
  & \multicolumn{2}{c|}{StegFormer}
  & \multicolumn{2}{c|}{UDH}
  & \multicolumn{2}{c|}{} \\
\cline{3-14}
  & & PSNR$\uparrow$ & SSIM$\uparrow$
  & PSNR$\uparrow$ & SSIM$\uparrow$
  & PSNR$\uparrow$ & SSIM$\uparrow$
  & PSNR$\uparrow$ & SSIM$\uparrow$
  & PSNR$\uparrow$ & SSIM$\uparrow$
  & PSNR$\uparrow$ & SSIM$\uparrow$ \\
\hline

\multirow{5}{*}{Each Contribution}
  & SRS W/O Stego Signal Extractor
  & 10.66 & 0.2033 & 10.68 & 0.1569
  & 9.14 & 0.1137 & 9.19 & 0.1184
  & 9.33 & 0.1145 & 9.80 & 0.1414 \\

  & SRS W/O Transformation Network
  & 15.41 & 0.5701 & 19.12 & 0.7221
  & 20.65 & 0.7093 & 13.08 & 0.4179
  & 21.47 & 0.6649 & 17.95 & 0.6169 \\

  & SRS W/O $\mathcal{L}_{\mathrm{align}}$
  & 16.23 & 0.7524 & 18.60 & 0.7926
  & 23.11 & 0.8738 & 11.70 & 0.4607
  & 18.02 & 0.7125 & 17.53 & 0.7184 \\

  & SRS W/O $\mathcal{L}_\mathrm{rev}$
  & 14.25 & 0.5894 & 9.39 & 0.2852
  & 17.62 & 0.6194 & 8.51 & 0.3280
  & 16.03 & 0.5059 & 13.16 & 0.4656 \\

  & SRS W/O $\mathcal{L}_{D}$
  & 16.20 & 0.7378 & 18.58 & 0.7691
  & 24.10 & 0.8371 & 16.50 & 0.5242
  & 21.96 & 0.7354 & 19.47 & 0.7207 \\
\hline

\multirow{5}{*}{Multiple Extractors}
  & SRS-Random
  & 12.71 & 0.3886 & 13.24 & 0.4876
  & 12.60 & 0.3407 & 9.59 & 0.2064
  & 14.14 & 0.4149 & 12.46 & 0.3676 \\

  & SRS-Fixed
  & 15.24 & 0.6928 & 18.76 & 0.7695
  & 24.94 & 0.8754 & 22.91 & 0.7902
  & 20.56 & 0.6899 & 20.48 & 0.7636 \\

  & SRS-Residual
  & 17.48 & 0.7384 & 17.07 & 0.7099
  & 16.66 & 0.6153 & 15.46 & 0.6076
  & \textbf{23.51} & \textbf{0.7792}
  & 18.04 & 0.6901 \\

  & SRS-SRNet
  & 9.71 & 0.2253 & 9.75 & 0.2252
  & 11.04 & 0.2864 & 10.10 & 0.2173
  & 10.71 & 0.2532 & 10.26 & 0.2415 \\

  & SRS-HPF
  & 11.16 & 0.1777 & 9.81 & 0.1519
  & 9.62 & 0.1455 & 9.68 & 0.1341
  & 14.27 & 0.2578 & 10.91 & 0.1734 \\
\hline

\multirow{1}{*}{Default}
  & SRS
  & \textbf{17.58} & \textbf{0.7674}
  & \textbf{19.69} & \textbf{0.7942}
  & \textbf{26.54} & \textbf{0.8777}
  & \textbf{25.32} & \textbf{0.8458}
  & 22.47 & 0.7649
  & \textbf{22.32} & \textbf{0.8100} \\
\hline

\end{tabular}%
}
\endgroup
\end{table*}

\subsection{Ablation Study}
\label{5.6}

We evaluate the contributions of the main components, loss functions, and extractor designs in SRS. All experiments follow the closed-set setting on COCO (Sec.~\ref{5.3}), using DAH as the publicly available model and the remaining five models as targets, with 50 secret--stego pairs per target.

\noindent\textbf{Component Ablation.}
We evaluate five variants: (1) w/o Extractor, where the Transformation Network directly takes stego images as input; (2) w/o Transformation, where the extractor output $F$ is used for recovery; and (3--5) w/o $\mathcal{L}_{\mathrm{align}}$, $\mathcal{L}_{\mathrm{rev}}$, or $\mathcal{L}_{D}$, respectively. As shown in Table~\ref{tab:ablation_module}, removing the extractor reduces the average PSNR and SSIM to 9.80 dB and 0.1414, while removing the Transformation Network yields 17.95 dB and 0.6169, confirming the importance of both components. The latter affects Baluja and UDH less than HiNet and StegFormer, indicating different adaptation requirements across target models. Their revealing-network parameter counts are provided in Table~\ref{tab:revealing_param}.

The loss ablations further demonstrate the importance of the training objectives. Compared with full SRS (22.32 dB), removing $\mathcal{L}_{\mathrm{align}}$, $\mathcal{L}_{\mathrm{rev}}$, or $\mathcal{L}_{D}$ reduces the average PSNR to 17.53, 13.16, and 19.47 dB, respectively. Removing $\mathcal{L}_{\mathrm{rev}}$ causes the largest decline, highlighting the importance of direct reconstruction supervision.

\noindent\textbf{Comparison of Multiple Extractors.}
To examine the effects of pretrained initialization and target adaptation, we compare SRS-Random, which initializes the extractor randomly, and SRS-Fixed, which freezes the pretrained public revealing network. We also evaluate three alternative extraction strategies: SRS-Residual, using stego--cover residuals; SRS-SRNet, using features from a pretrained SRNet; and SRS-HPF, using FFT-based high-pass filtering. As shown in Table~\ref{tab:ablation_module}, SRS-Random achieves only 12.46 dB PSNR and 0.3676 SSIM, while SRS-Fixed improves to 20.48 dB and 0.7636. Full SRS further achieves 22.32 dB and 0.8100, demonstrating the benefits of both pretrained initialization and target-specific adaptation.

Among the alternative strategies, SRS-Residual achieves competitive results and even outperforms SRS on UDH, consistent with UDH's additive embedding design. However, it requires the corresponding cover images and thus serves as a cover-informed reference outside our threat model. SRS-SRNet and SRS-HPF achieve only 10.26 dB/0.2415 and 10.91 dB/0.1734 in PSNR/SSIM, respectively, indicating that the tested detection-oriented features and high-frequency filtering are less effective for secret recovery.

\section{Discussion}
\noindent\textbf{Limitations.}
SRS focuses on cover-based large-capacity image steganography that embeds unencrypted secret images. Its signal extraction mechanism does not directly extend to coverless steganography, where secret images are concealed without modifying existing cover images. Moreover, SRS cannot recover the original secret-image content from cryptographically encrypted payloads without the decryption key. Extending SRS to other steganography paradigms and payload formats remains a direction for future work.

\noindent\textbf{Potential Countermeasures.}
Scrambling or encrypting secret images before embedding can hinder SRS (Appendix~\ref{insight}), but such preprocessing faces practical obstacles. Permutation-based scrambling, such as block permutation and Arnold transformation, degrades legitimate recovery under the tested settings. More importantly, permutation-only ciphers are vulnerable to plaintext attacks requiring only a small number of known or chosen plaintext images~\cite{li2008general,jolfaei2016security}. When a key is reused across communications, the secret--stego pairs available in our threat model may thus expose the permutation. Strong encryption such as AES produces noise-like ciphertexts whose decryption is sensitive to the pixel errors introduced by lossy revealing, preventing reliable recovery even for the legitimate receiver.

\section{Conclusion}
In this paper, we proposed Secret Recovery Steganalysis (SRS) to extend image steganalysis from detection to secret recovery. Leveraging \textit{signal extraction transferability}, SRS uses a publicly available revealing network as a prior to extract secret-related representations and reconstructs secret images through a Transformation Network. This enables recovery from unknown target steganography models using only a few secret--stego pairs, without access to the corresponding cover images or target model internals. Experiments across six steganography models and three datasets demonstrate effective recovery under both closed- and open-set settings, achieving high-quality reconstruction with 50 training pairs and recovering recognizable secret content with as few as five pairs. Experiments on real-world image-sharing platforms further show that SRS can achieve recovery quality comparable to that of the corresponding target revealing networks after transmission. Incorporating SRS-derived information into existing steganalysis methods also improves their detection performance. These findings extend image steganalysis beyond conventional detection and demonstrate the potential of secret recovery for digital forensics and covert communication analysis. Future work will explore broader steganography settings and additional payload formats.

\bibliographystyle{ACM-Reference-Format}
\bibliography{references}

\appendix

\section{Impact of the Hyperparameter \texorpdfstring{$\lambda$}{lambda}}
\label{canshu}

\begin{figure}[htbp]
    \centering
    \includegraphics[width= 0.9\linewidth]{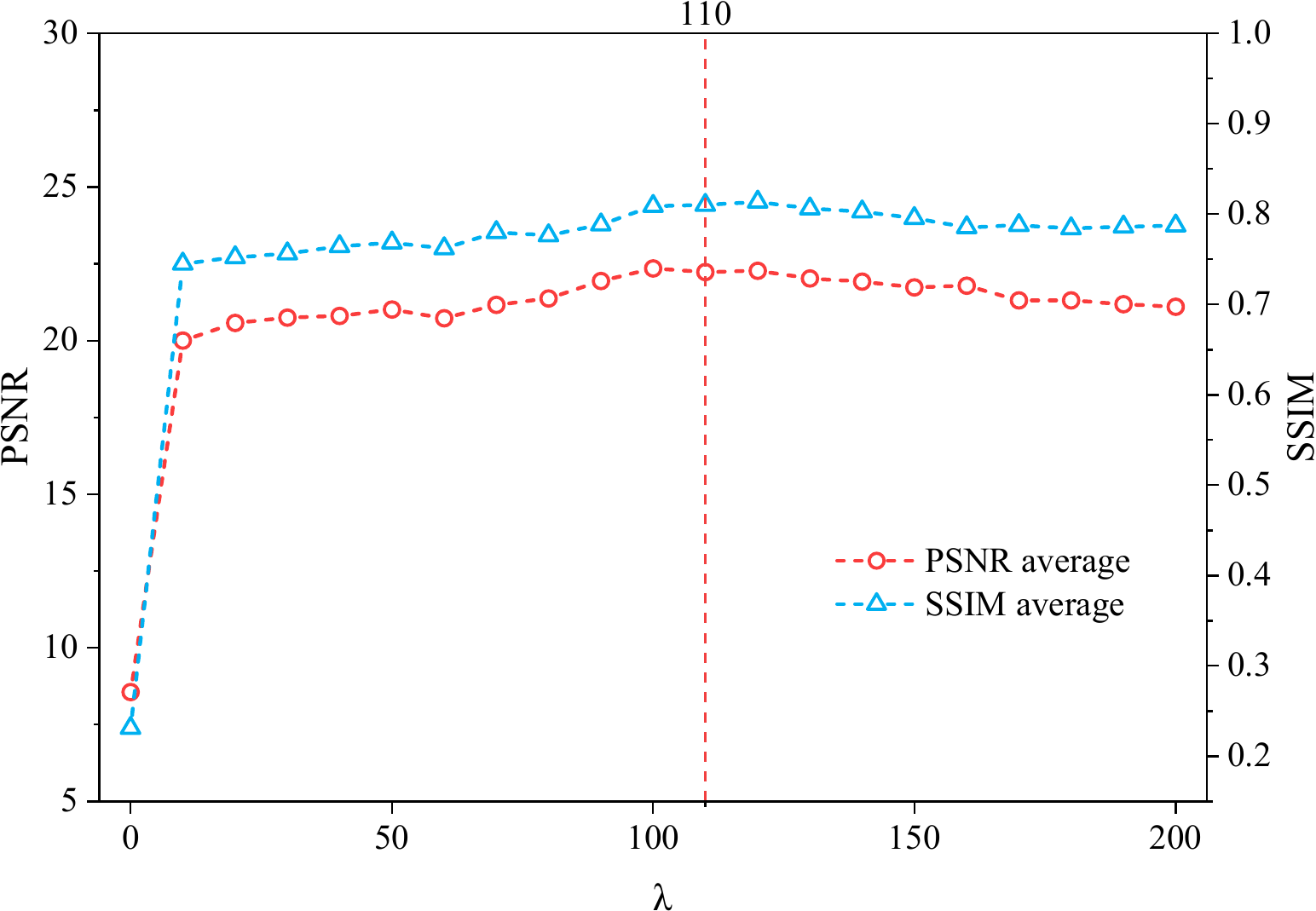}
    \caption{Impact of the hyperparameter $\lambda$ on the average recovery performance of SRS across five target models. The optimal value of $\lambda$ is set to 110.}
    \label{canshuf}
\end{figure}

As discussed in Sec.~\ref{4.3}, the hyperparameter $\lambda$ controls the trade-off between the adversarial term and the L1 reconstruction term in $\mathcal{L}_\mathrm{rev}$. To systematically evaluate the effect of $\lambda$ on recovery performance, we conduct a series of experiments on closed-set COCO using DAH as the publicly available model, with $N=50$ and $\lambda$ varied from 0 to 200. For each value, we report the average PSNR and SSIM across all five target steganography models.

Figure \ref{canshuf} presents the results. When $\lambda=0$, the model is trained solely with the adversarial loss, leading to poor recovery quality and low PSNR/SSIM scores. As $\lambda$ increases, both PSNR and SSIM improve sharply, indicating that the L1 loss provides essential pixel-level guidance for structural fidelity. Beyond $\lambda=50$, the performance gains begin to plateau, and the model maintains consistently high recovery quality over a broad range of $\lambda$ values. This suggests that the framework is robust to the precise choice of $\lambda$, as long as the reconstruction loss is sufficiently weighted.

Based on these observations, we select $\lambda=110$ for all subsequent experiments, as it achieves a strong and stable balance between adversarial and reconstruction objectives, yielding near-optimal results across all target models.

\begin{table}[t!]
\centering
\caption{Recovery performance of SRS and the legitimate receiver under different preprocessing schemes}
\label{encry}
\small{
\resizebox{\linewidth}{!}{

\begin{tabular}{|c|cc|cc|cc|cc|}
\hline
\multirow{3}{*}{Methods} & \multicolumn{8}{c|}{Preprocessing Schemes} \\
\cline{2-9}
 & \multicolumn{2}{c|}{Block 4$\times$4} & \multicolumn{2}{c|}{Block 32$\times$32} & \multicolumn{2}{c|}{Arnold} & \multicolumn{2}{c|}{AES} \\
\cline{2-9}
 & PSNR & SSIM & PSNR & SSIM & PSNR & SSIM & PSNR & SSIM \\
\hline
Receiver & 24.15 & 0.6721 & 23.95 & 0.6500 & 21.58 & 0.5913 & 8.28 & 0.0091 \\
SRS & 9.42 & 0.2377 & 9.27 & 0.2250 & 9.40 & 0.2115 & 7.87 & 0.1593 \\
\hline
\end{tabular}}}
\end{table}

\section{Analysis of Potential Countermeasures}
\label{insight}
We evaluate four secret-image preprocessing schemes against SRS: block-based permutation with $4\times4$ and $32\times32$ blocks, Arnold transformation, and AES encryption. Each scheme is applied to secret images before embedding with StegFormer on COCO without retraining the steganography model, and the legitimate receiver inverts the preprocessing with the key after revealing. Following the main setting, SRS is trained with 50 secret--stego pairs without access to the key.

As shown in Table~\ref{encry}, all four schemes reduce SRS to below 9.5 dB PSNR. However, they also impose substantial costs on legitimate recovery. Compared with the unprocessed setting (31.71 dB / 0.9133), permutation-based schemes reduce the receiver's performance to 21.58--24.15 dB PSNR and 0.5913--0.6721 SSIM, while AES prevents reliable recovery altogether (8.28 dB / 0.0091), since the pixel errors introduced by lossy revealing propagate through decryption. Moreover, permutation-based schemes are permutation-only ciphers, which are vulnerable to plaintext attacks requiring only a small number of known or chosen plaintext images~\cite{li2008general,jolfaei2016security}. In the known-message setting considered in this paper, a reused key may therefore be estimated from the available secret--stego pairs. Effective countermeasures thus need to resist plaintext attacks while remaining compatible with lossy revealing.

\begin{figure}[t!]
\centering
\includegraphics[width=0.85\linewidth]{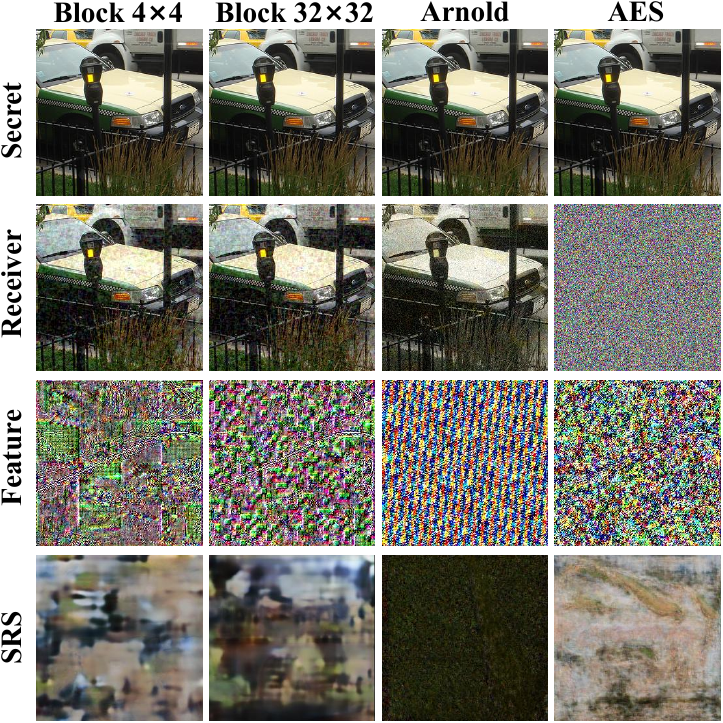}
\caption{Visual comparison of SRS recovery results under different preprocessing schemes.}
\label{fig:fang}
\end{figure}

\begin{table}[t!]
  \centering
  \caption{Recovery performance (PSNR and SSIM) of six large-capacity image steganography models}
  \label{tab:model_rec}
  \small
  \begin{tabular}{|c|cc|cc|cc|}
    \hline
    \multirow{2}{*}{Models} & \multicolumn{2}{c|}{COCO} & \multicolumn{2}{c|}{DIV2K} & \multicolumn{2}{c|}{ImageNet} \\
    \cline{2-7}
    & PSNR & SSIM & PSNR & SSIM & PSNR & SSIM \\
    \hline
    Weng        & 19.49 & 0.8341 & 21.15 & 0.8442 & 19.23 & 0.8277 \\
    Baluja      & 20.76 & 0.8453 & 21.46 & 0.8486 & 20.57 & 0.8425 \\
    DAH         & 26.03 & 0.8955 & 27.44 & 0.9016 & 25.98 & 0.8897 \\
    HiNet       & 29.91 & 0.9168 & 31.32 & 0.9285 & 29.47 & 0.9112 \\
    StegFormer  & 31.71 & 0.9133 & 34.89 & 0.9536 & 31.14 & 0.9091 \\
    UDH         & 24.59 & 0.8898 & 24.85 & 0.8979 & 24.50 & 0.8814 \\
    \hline
  \end{tabular}
\end{table}
\section{Retraining Steganography Models}
\label{retrain}

We retrain six representative large-capacity image steganography models on three datasets: COCO~\cite{lin2014coco}, DIV2K~\cite{div2k}, and ImageNet~\cite{russakovsky2015imagenet}. For each dataset, we construct 100,000 cover--secret image pairs for training and 2,000 pairs for testing. The optimizer and learning rate follow the default configurations in the corresponding GitHub repositories, and each model is trained for 100K iterations.

Unlike the original implementations, where the output tensor of the hiding network is directly fed into the revealing network, we save the generated stego images in PNG format and then reload them as tensors before inputting them to the revealing network. This process involves conversion from float32 to uint8 and back to float32, which may cause the loss of subtle secret-related embedding signals.

As shown in Table~\ref{tab:model_rec}, the recovery performance of our retrained models is lower than that reported in the original papers. This discrepancy mainly comes from our experimental design, which simulates a more practical setting where stego images are stored and transmitted as image files rather than kept as intermediate tensors. While this setting better reflects real-world usage, it inevitably introduces information loss during format conversion and leads to degraded recovery performance.

\section{Training Procedure}
\label{app:training}

\begin{algorithm}[H]
\caption{Training Procedure of SRS}
\label{alg:srs_training}
\begin{algorithmic}[1]
\Require Training set $\mathcal{S}=\{(I_{\mathrm{stego}}^i,
I_{\mathrm{secret}}^i)\}_{i=1}^{N}$; public revealing
network $R_{\mathrm{pub}}$; iterations $T$
\Ensure Trained extractor $E$ and generator $G$

\State Initialize $E$ from $R_{\mathrm{pub}}$;
initialize $G$ and $D$

\For{$t=1$ to $T$}
    \State Sample mini-batch
    $(I_{\mathrm{stego}},I_{\mathrm{secret}})$
    from $\mathcal{S}$

    \State \textbf{Step 1: Discriminator update}
    \State Freeze $E,G$; unfreeze $D$
    \State $F \gets E(I_{\mathrm{stego}})$
    \State $\hat{I} \gets G(F)$
    \State $D \gets \Call{Update}{D,\mathcal{L}_{D}}$

    \State \textbf{Step 2: Extractor adaptation}
    \State Freeze $G,D$; unfreeze $E$
    \State $F \gets E(I_{\mathrm{stego}})$
    \State $E \gets \Call{Update}{E,\mathcal{L}_\mathrm{align}}$

    \State \textbf{Step 3: Transformation learning}
    \State Freeze $E,D$; unfreeze $G$
    \State $F \gets E(I_{\mathrm{stego}})$
    \State $\hat{I} \gets G(F)$
    \State $G \gets \Call{Update}{G,\mathcal{L}_\mathrm{rev}}$

    \State \textbf{Step 4: Joint refinement}
    \State Freeze $D$; unfreeze $E,G$
    \State $F \gets E(I_{\mathrm{stego}})$
    \State $\hat{I} \gets G(F)$
    \State $(E,G) \gets
    \Call{Update}{(E,G),\mathcal{L}_\mathrm{rev}}$
\EndFor

\State \Return $E,G$
\end{algorithmic}
\end{algorithm}

\section{Additional Results and Network Architectures}

\begin{figure}[H]
    \centering
    \includegraphics[width=1\linewidth]{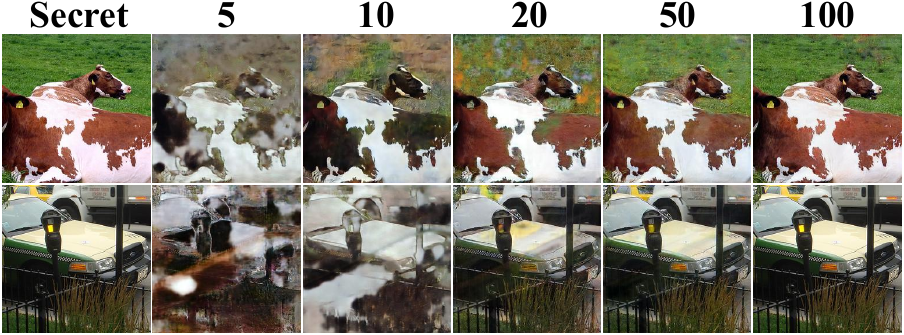}
    \caption{Open-set visual recovery results of SRS against StegFormer on COCO using different numbers of training image pairs ($N$). Each column shows recovered secret images with $N = 5, 10, 20, 50,$ and $100$ training pairs.}
    \label{fig:visualstege}
\end{figure}

\begin{table*}[t!]
\centering
\caption{Stego detection performance (Acc and F1) of five baseline
models and their SRS-enhanced counterparts on COCO.
Each detector is trained with 20 cover--stego pairs and evaluated
on 5,000 unseen pairs. SRS-enhanced models use features extracted
by the Stego Signal Extractor as input. Average denotes the
mean performance across five target steganography models.}
\label{tab:de_comparison}

\small
\setlength{\tabcolsep}{4pt}
\renewcommand{\arraystretch}{1.15}

\begin{tabular*}{\textwidth}
{@{\extracolsep{\fill}}l*{12}{c}}
\toprule

\multirow{2}{*}{Method}
& \multicolumn{2}{c}{Weng}
& \multicolumn{2}{c}{Baluja}
& \multicolumn{2}{c}{HiNet}
& \multicolumn{2}{c}{StegFormer}
& \multicolumn{2}{c}{UDH}
& \multicolumn{2}{c}{Average} \\

\cmidrule(lr){2-3}
\cmidrule(lr){4-5}
\cmidrule(lr){6-7}
\cmidrule(lr){8-9}
\cmidrule(lr){10-11}
\cmidrule(lr){12-13}

& Acc & F1
& Acc & F1
& Acc & F1
& Acc & F1
& Acc & F1
& Acc & F1 \\

\midrule

YeNet
& 0.7621 & 0.7273
& 0.5028 & 0.4147
& 0.9299 & 0.9263
& 0.5010 & 0.4719
& 0.5027 & 0.5522
& 0.6397 & 0.6185 \\

\textbf{SRS-YeNet}
& 0.9713 & 0.9713
& 0.7601 & 0.7695
& 0.9514 & 0.9514
& 0.7733 & 0.7280
& 0.8753 & 0.8608
& 0.8663 & 0.8562 \\

\cmidrule(lr){1-13}

SRNet
& 0.8562 & 0.8644
& 0.5236 & 0.5537
& 0.9836 & 0.9834
& 0.5045 & 0.4591
& 0.9068 & 0.9101
& 0.7549 & 0.7541 \\

\textbf{SRS-SRNet}
& 0.9835 & 0.9836
& 0.8905 & 0.8967
& 0.9950 & 0.9950
& 0.7982 & 0.8110
& 0.9922 & 0.9921
& 0.9319 & 0.9357 \\

\cmidrule(lr){1-13}

S-DFNet
& 0.9039 & 0.9043
& 0.6042 & 0.6291
& 0.9703 & 0.9702
& 0.5010 & 0.4169
& 0.7713 & 0.7711
& 0.7501 & 0.7383 \\

\textbf{SRS-S-DFNet}
& 0.9974 & 0.9974
& 0.8578 & 0.8509
& 0.9974 & 0.9974
& 0.8370 & 0.8471
& 0.9881 & 0.9879
& 0.9355 & 0.9361 \\

\cmidrule(lr){1-13}

SiaStegNet
& 0.9804 & 0.9811
& 0.8478 & 0.8491
& 0.9824 & 0.9803
& 0.6370 & 0.6571
& 0.9871 & 0.9872
& 0.8869 & 0.8910 \\

\textbf{SRS-SiaStegNet}
& 0.9994 & 0.9994
& 0.9213 & 0.9169
& 0.9982 & 0.9982
& 0.9024 & 0.8940
& 0.9967 & 0.9968
& 0.9636 & 0.9611 \\

\cmidrule(lr){1-13}

ResNet50
& 0.7127 & 0.7768
& 0.8440 & 0.8539
& 0.8514 & 0.8258
& 0.5427 & 0.6898
& 0.8487 & 0.8221
& 0.7599 & 0.7937 \\

\textbf{SRS-ResNet50}
& 0.9865 & 0.9864
& 0.9058 & 0.9084
& 0.9935 & 0.9941
& 0.8571 & 0.8699
& 0.9995 & 0.9995
& 0.9485 & 0.9517 \\

\bottomrule
\end{tabular*}
\end{table*}
\begin{table}[H]
  \centering
  \caption{Architecture of the Generator}
  \label{tab:G_arch}
  \begin{tabular}{|c|c|c|c|c|}
    \hline
    Layer type & Filter size & Channels & Stride & Activation \\
    \hline
    Conv      & $3\times3$ & 64   & 1 & ReLU \\
    Conv      & $3\times3$ & 64   & 1 & ReLU \\
    MaxPool   & $2\times2$ & 64   & 2 & -    \\
    Conv      & $3\times3$ & 128  & 1 & ReLU \\
    Conv      & $3\times3$ & 128  & 1 & ReLU \\
    MaxPool   & $2\times2$ & 128  & 2 & -    \\
    Conv      & $3\times3$ & 256  & 1 & ReLU \\
    Conv      & $3\times3$ & 256  & 1 & ReLU \\
    MaxPool   & $2\times2$ & 256  & 2 & -    \\
    Conv      & $3\times3$ & 512  & 1 & ReLU \\
    Conv      & $3\times3$ & 512  & 1 & ReLU \\
    MaxPool   & $2\times2$ & 512  & 2 & -    \\
    Conv      & $3\times3$ & 1024 & 1 & ReLU \\
    Conv      & $3\times3$ & 1024 & 1 & ReLU \\
    UpSample  & $2$        & 512  & - & -    \\
    Conv      & $3\times3$ & 512  & 1 & ReLU \\
    Conv      & $3\times3$ & 512  & 1 & ReLU \\
    UpSample  & $2$        & 256  & - & -    \\
    Conv      & $3\times3$ & 256  & 1 & ReLU \\
    Conv      & $3\times3$ & 256  & 1 & ReLU \\
    UpSample  & $2$        & 128  & - & -    \\
    Conv      & $3\times3$ & 128  & 1 & ReLU \\
    Conv      & $3\times3$ & 128  & 1 & ReLU \\
    UpSample  & $2$        & 64   & - & -    \\
    Conv      & $3\times3$ & 64   & 1 & ReLU \\
    Conv      & $3\times3$ & 64   & 1 & ReLU \\
    Conv      & $1\times1$ & 3    & 1 & -    \\
    \hline
  \end{tabular}
\end{table}

\begin{table}[H]
\centering
\caption{Architecture of the Discriminator}
\label{D_arh}
\small
\begin{tabular}{|c|c|c|c|c|}
\hline
Layer type & Filter size & Channels & Stride & Activations \\
\hline
Conv      & $4 \times 4$ & 64   & 2 & LeakyReLU \\
BN        & -            & 64   & - & -              \\
Conv      & $4 \times 4$ & 128  & 2 & LeakyReLU \\
BN        & -            & 128  & - & -              \\
Conv      & $4 \times 4$ & 256  & 2 & LeakyReLU \\
BN        & -            & 256  & - & -              \\
Conv      & $4 \times 4$ & 512  & 1 & LeakyReLU \\
BN        & -            & 512  & - & -              \\
Conv      & $4 \times 4$ & 1    & 1 & -              \\
\hline
\end{tabular}
\end{table}

\begin{table}[H]
\centering
\caption{Number of parameters in revealing networks of different steganography models.}
\label{tab:revealing_param}
\small
\begin{tabular}{|c|c|}
\hline
Revealing Networks      & Number of Parameters \\
\hline
$R_\mathrm{Weng}$        & 1.13 M \\
$R_\mathrm{Baluja}$      & 0.46 M \\
$R_\mathrm{DAH}$         & 0.74 M \\
$R_\mathrm{HiNet}$       & 4.05 M \\
$R_\mathrm{StegFormer}$  & 69.74 M \\
$R_\mathrm{UDH}$         & 0.74 M \\
\hline
\end{tabular}

\end{table}

\end{document}